\documentclass{article}

\usepackage{arxiv}

\usepackage[utf8]{inputenc} 
\usepackage[T1]{fontenc}    
\usepackage{hyperref}       
\usepackage{url}            
\usepackage{booktabs}       
\usepackage{amsfonts}       
\usepackage{nicefrac}       
\usepackage{microtype}      
\usepackage{lipsum}		
\usepackage{graphicx}
\usepackage[numbers,square,sort&compress]{natbib}
\usepackage{doi}

\usepackage{xcolor}

\newcommand{\tbi}{\textsc{Trial by INVEST}}
\newcommand{\sk}{\textsc{Skala}}
\newcommand{\dst}{\Delta E_{\mathrm{ST}}}

\newcommand{\fo}{\mathrm{FO}}

\newcommand{\figslot}[4]{\begin{figure}[htbp]\centering\IfFileExists{figures/#1.pdf}{\includegraphics[width=0.94\linewidth]{figures/#1.pdf}}{\IfFileExists{figures/#1.png}{\includegraphics[width=0.94\linewidth]{figures/#1.png}}{\fbox{\parbox[c][#2][c]{0.88\linewidth}{\centering\textbf{Figure placeholder}\\[0.6em]\texttt{\detokenize{#1.pdf}}\\[0.6em]#3}}}}\caption{#4}\label{fig:#1}\end{figure}}

\title{
Trial by Hund's Rule:\\[0.4em]
Appraisal of the Skala Neural Exchange--Correlation
Functional in Inverted Singlet--Triplet Systems
}

\author{ 
{Atreyee Majumdar}\\
	Tata Institute of Fundamental Research\\
	Hyderabad 500046, India \\
    \texttt{atreyeem@tifrh.res.in} \\
\And
    {Raghunathan Ramakrishnan}\thanks{Corresponding author} \\
	Tata Institute of Fundamental Research\\
	Hyderabad 500046, India \\
	\texttt{ramakrishnan@tifrh.res.in} \\
}

\renewcommand{\shorttitle}{}

\hypersetup{
pdftitle={Trial by Hund's Rule},
pdfsubject={q-bio.NC, q-bio.QM},
pdfauthor={A.~Majumdar, R.~Ramakrishnan},
pdfkeywords={First keyword, Second keyword, More},
}

\begin{document}
\maketitle

\begin{abstract}
Inverted singlet--triplet (INVEST) gaps provide a stringent test of exchange--correlation (XC) functionals owing to the competition between exchange and differential
electron correlation. 
We investigate the ability of the machine-learned \sk{}-1.1 functional to recover
singlet--triplet inversion across a benchmark of 363 molecules comprising azaphenalenes, boron--nitrogen-substituted polycyclic aromatic hydrocarbons, and
non-alternant hydrocarbons, of which 99 exhibit inversion at the L-CC2 level. 
We compare frozen-orbital and state-specific $\Delta$SCF calculations targeting HOMO$\rightarrow$LUMO excitations with conventional density functionals and double-hybrid time-dependent density functional theory.
Among the functionals investigated, \sk{} uniquely recovers inversion using frozen ground-state orbitals, yielding a balanced classification accuracy of 69.4\%, which increases to 83.6\% upon orbital relaxation.
Despite substantial errors in individual frozen-orbital excitation energies and weak correlation with the reference INVEST gaps, inversion shows chemically meaningful structural and topological selectivity. 
All seven reference INVEST non-alternant hydrocarbons are correctly identified, whereas frozen-orbital inversion in azaphenalenes is confined to molecules without
nitrogen substitution at topologically charge-destabilizing positions. 
Representative boron--nitrogen-substituted systems further reveal contrasting behaviour between azaphenalene-like and helical structural motifs.
Non-self-consistent evaluation of \sk{} on frozen PBE ground-state orbitals yields a balanced
classification accuracy of 68.4\%, despite the inability of PBE itself to predict inversion using the same orbitals.
These findings suggest that machine-learned XC functionals can uncover and exploit latent
electronic-structure information encoded in ground-state densities and orbitals that
conventional density functional approximations fail to translate into the appropriate spin-dependent energetics.
\end{abstract}


\section{Introduction}

For singlet and triplet states arising from the same electronic configuration, Hund's rule generally favours the triplet state owing to the exchange stabilization associated with parallel electron spins\cite{kutzelnigg1996hund}.
However, a small class of organic molecules exhibits inverted singlet--triplet (INVEST) gaps, wherein the lowest singlet excited state ($S_1$) lies below the lowest triplet state ($T_1$)\cite{loos2023heptazine,de2019inverted,majumdar2026insights,garner2023double,
majumdar2025unlocking}.
Such inversion is attractive for organic light-emitting diodes (OLEDs), as it renders
reverse intersystem crossing (rISC) energetically downhill, enabling efficient
harvesting of triplet excitations\cite{aizawa2022delayed,won2023inverted}.
Nevertheless, the limited experimental evidence for negative singlet--triplet gaps
\cite{leupin1980low,ehrmaier2019singlet,
aizawa2022delayed,actis2023singlet,
wilson2024spectroscopic,kusakabe2024inverted} emphasizes the need for reliable electronic-structure methods to describe singlet--triplet inversion.

Singlet--triplet inversion arises from a delicate balance between exchange interactions that
preferentially stabilize the triplet state and differential electron correlation that can preferentially stabilize the singlet state. 
Correlated wavefunction studies have highlighted the importance of coupling with doubly and
higher-order excited configurations in describing this differential stabilization
\cite{de2019inverted,ehrmaier2019singlet,
pollice2021organic,loos2023heptazine,
loos2025correction,tuvckova2022origin,
ricci2021singlet,majumdar2025unlocking,
majumdar2026insights}.
This explains, in part, the limitations of conventional adiabatic linear-response time-dependent density functional theory (LR-TDDFT) and the improved performance of double-hybrid functionals incorporating perturbative doubles corrections within the
Tamm--Dancoff approximation
\cite{ghosh2022origin,sancho2022violation,
casanova2021time,alipour2022any,wang2023inverted,
majumdar2025leveraging}.

An alternative route to inversion is provided by state-specific orbital relaxation and spin
polarization within the unrestricted $\Delta$SCF framework
\cite{kunze2024deltadft,drwal2023role,tuvckova2022origin}.
Chanda and co-workers\cite{chanda2024benchmark,chanda2025benchmark} highlighted the importance of balancing static and dynamic correlation and showed that unrestricted orbital relaxation can partially mimic higher-order correlation effects through spin polarization, albeit with spin contamination.
Similarly, Valverde and co-workers \cite{valverde2025can} reported that unrestricted
$\Delta$SCF generally recovers inversion where restricted open-shell Kohn--Sham (ROKS) calculations with conventional functionals fail, although quantitative agreement with EOM-CCSD remains strongly functional-dependent.
Exact exchange plays a dual role here: while its explicit contribution to common spatial orbitals opposes inversion, its influence on orbital relaxation and spin polarization may preferentially stabilize the mixed-spin configuration in unrestricted calculations.
Dreuw and Hoffmann \cite{dreuw2023inverted} employed the maximum overlap method (MOM) to obtain
state-specific unrestricted Hartree--Fock references for $\Delta$CCSD and $\Delta$CCSD(T) calculations.
While $\Delta$CCSD predicted substantial inversion, including perturbative triples restored conventional singlet--triplet ordering for the molecules investigated, highlighting the importance of a balanced description of differential electron correlation in the singlet and triplet states.

Machine learning (ML) has been extensively explored in electronic-structure theory, extending beyond direct molecular property prediction to develop quantum mechanical approximations.
Examples include the learning of molecule-specific semiempirical Hamiltonian parameters \cite{Dral2015}, density-functional tight-binding repulsive potentials
\cite{kranz2018generalized}, corrections to approximate quantum chemical methods through $\Delta$-ML\cite{Ramakrishnan2015}, and Wigner intracule functionals for predicting electron-correlation energies from Hartree--Fock-derived two-electron phase-space
distributions \cite{bhavsar2019machine}.
Related developments include molecular-orbital-based correlation energy models \cite{Welborn2018}, machine-learned kinetic energy functionals
\cite{Snyder2012}, and exchange--correlation (XC) functionals \cite{Nagai2020}.
More recent approaches, such as DM21\cite{Kirkpatrick2021} and CIDER
\cite{Bystrom2022,Bystrom2024}, have demonstrated the importance of physical constraints and nonlocal electronic descriptors in functional development.

The \sk{} functional extends these efforts by learning a nonlocal XC energy functional from high-accuracy electronic-structure reference data within the generalized Kohn--Sham framework
\citep{luise2025accurate,skala11}. 
It expresses the XC energy in terms of the spin-polarized local density approximation (LDA)
exchange energy density and a bounded neural-network-based enhancement factor:
\begin{equation}
    E_{\mathrm{XC}}^{\mathrm{Skala}}
    =
    \int e_{\mathrm{X}}^{\mathrm{LDA}}
    \bigl(\rho_\alpha(\mathbf{r}),
          \rho_\beta(\mathbf{r})\bigr)
    f_\theta[\mathbf{x}](\mathbf{r})
    \,d\mathbf{r},
    \label{eq:skala_xc}
\end{equation}
where $e_{\mathrm{X}}^{\mathrm{LDA}}$ is the spin-polarized LDA exchange energy density,
$\mathbf{x}$ denotes the electronic input features, and $\theta$ represents the trainable parameters of the neural network.
The functional employs seven semilocal meta-GGA descriptors comprising spin-resolved electron
densities, density-gradient invariants, and kinetic energy densities.
Importantly, the enhancement factor in \sk{} is not a local function of these descriptors,
$f_\theta(\mathbf{x}(\mathbf{r}))$, but a nonlocal functional of their spatial distribution,
$f_\theta[\mathbf{x}](\mathbf{r})$.

Despite the absence of explicit Hartree--Fock exchange, the molecular ``thermometer'' proposed
by Grimme and co-workers \citep{grimme2026molecular} assigns \sk{} an effective
nonlocal exchange measure of $t_{\mathrm{X}}=43.1$, comparable to global hybrid functionals containing substantial fractions of exact exchange.
More recently, Luise and co-workers\citep{luise2025accurate} reported a value of 53.7
for \sk{}-1.1 using the same diagnostic, approaching the CCSD(T) reference value of 60.0.
Although this measure should not be interpreted as an explicit fraction of Hartree--Fock exchange, these findings show how learned nonlocal XC representations can emulate energetic effects conventionally associated with Fock exchange without directly evaluating it.

Trushin and K\"uhne recently investigated vertical excitation energies using \sk{}-1.1 within unrestricted and restricted open-shell $\Delta$SCF frameworks \citep{trushin2026}.
For eight INVEST molecules, the spin-purified unrestricted singlet--triplet gap MAE was 0.050~eV
with \sk{}, compared with 0.113, 0.140, and 0.178~eV for PBE, r$^2$SCAN, and PBE0, respectively.
More significantly, on common ROKS-optimized spatial orbitals, \sk{} recovered inversion for seven of the eight molecules, whereas the conventional functionals consistently predicted positive gaps.
Six inversions persisted following independent restricted triplet optimization.
Cross-functional evaluations further indicated that this behaviour originates predominantly from
the learned XC energy expression rather than the orbitals generated by its XC potential.
Since mixed-spin and triplet configurations constructed from common spatial orbitals have
identical spin-summed densities but different spin-resolved electronic descriptors, their
multiplet-sum energy splitting is determined entirely by differential XC contributions.
These observations suggest that \sk{} can recover inversion without differential excited-state orbital relaxation, although whether this reflects an implicit recovery of higher-order correlation effects remains an open question.

An important question arising from these findings is whether the learned XC energetics are sufficient to recover inversion even when the excited-state configurations are constructed directly from unrelaxed ground-state orbitals.
Furthermore, it remains unclear whether this capability is transferable across chemically
distinct molecular families and whether the occurrence of frozen-orbital inversion exhibits
systematic structural and topological selectivity.

Non-self-consistent evaluation of XC energies on orbitals generated by simpler functionals has a
long history in DFT development\citep{becke1993,perdew2004} and has subsequently
been rationalized within density-corrected DFT through the distinction between functional-driven
and density-driven errors\citep{kim2013,wasserman2017,sim2022}.
In this context, cross-functional energy evaluation raises a related but distinct question: does a conventional XC functional's inability to recover singlet--triplet inversion necessarily imply that the ground-state electronic structure it generates lacks the information relevant to inversion, or does this information remain latent and unexploited by its XC energy expression? Machine-learned XC functionals provide an opportunity
to investigate this distinction. Here, latent electronic-structure information
refers to features of the ground-state densities and orbitals that are not adequately exploited
by the XC energy expression of the parent functional but can be accessed through an
alternative XC energy expression.

In this work, we undertake an extensive assessment of \sk{}-1.1 for predicting singlet--triplet energy gaps across a chemically diverse benchmark of 363 molecules comprising three molecular families: azaphenalenes (APs), non-alternant hydrocarbons (NAHs), and boron--nitrogen-substituted polycyclic aromatic hydrocarbons (BNPAHs).
By including both INVEST and non-INVEST molecules, we assess not only the quantitative accuracy of \sk{} but also its ability to discriminate between conventional and inverted singlet--triplet ordering.
Particular emphasis is placed on the frozen-orbital framework, which enables us to examine whether the learned spin-dependent XC energetics alone are sufficient to overcome the intrinsic
exchange-driven triplet preference.
Comparison with state-specific, orbitally relaxed $\Delta$SCF calculations allows us to investigate the relative importance of learned XC energetics and differential excited-state orbital relaxation, as well as their dependence on the underlying
molecular structure and topology.
Finally, through non-self-consistent evaluation of \sk{} on electronic configurations constructed from frozen PBE ground-state orbitals (FO-\sk{}@PBE), we investigate whether a
machine-learned XC functional can uncover and exploit latent electronic-structure information
encoded in the ground-state densities and orbitals generated by a conventional semilocal density
functional approximation.

\section{Methodology}

\subsection{Dataset}

The benchmark comprises 363 molecules belonging to three distinct molecular families: 
104 azaphenalenes (APs), 
72 boron--nitrogen-substituted polycyclic aromatic hydrocarbons (BNPAHs), and 
187 non-alternant hydrocarbons (NAHs)
\cite{majumdar2026insights,majumdar2025unlocking,
garner2023double}, collectively referred to hereafter as the \tbi{}
(TBI) dataset.
We collected the molecular geometries and reference vertical excitation energies from our earlier work\citep{majumdar2026optimized}.
All molecular geometries were optimized in their electronic ground states at the
$\omega$B97M-D4/def2-TZVP level of theory and verified to correspond to local minima on the
potential energy surface through harmonic vibrational frequency analysis.
All excitation energies and singlet--triplet gaps considered in this work correspond to vertical excitations evaluated at these optimized ground-state geometries.
Using vibrationally stable ground-state structures is particularly important for INVEST molecules. 
Topologically charge-destabilized variants of azaphenalenes have been shown to undergo
structural distortions that can eliminate the singlet--triplet inversion predicted at their
undistorted high-symmetry geometries\cite{majumdar2024influence,majumdar2026insights}.
Restricting the benchmark to vibrationally stable structures therefore avoids identifying inversion at structurally unstable configurations that do not represent equilibrium ground-state geometries.

\begin{figure}[htbp]
    \centering
    \includegraphics[width=\linewidth]
    {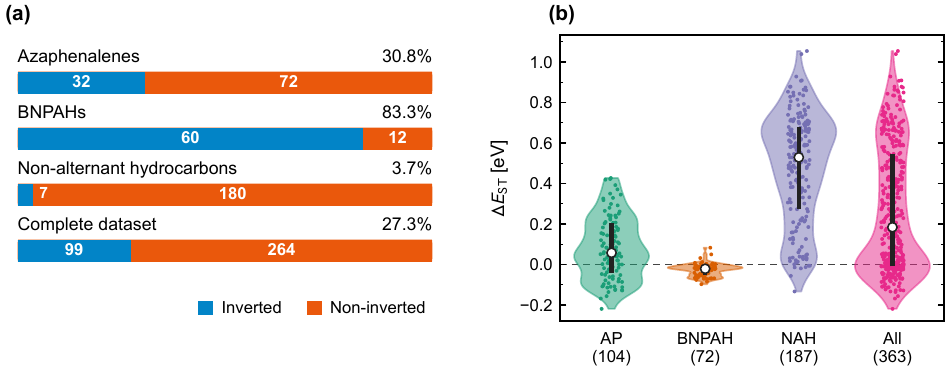}
    \caption{
    (a) Composition of the \tbi{} benchmark comprising
    363 molecules, of which 99 exhibit inverted
    singlet--triplet ordering according to vertical
    L-CC2/aug-cc-pVDZ calculations at
    $\omega$B97M-D4/def2-TZVP optimized ground-state
    geometries.
    Percentages and numbers indicate the fractions
    of reference INVEST systems and the corresponding
    molecular counts, respectively.
    (b) Distributions of the reference singlet--triplet
    gaps across the three molecular families and the
    complete dataset.
    White circles and vertical bars denote medians
    and interquartile ranges, respectively, while
    individual points represent molecules.
    }
    \label{fig:tbi_composition}
\end{figure}

The reference vertical excitation energies and singlet--triplet gaps were obtained at the
L-CC2/aug-cc-pVDZ level of theory. 
The accuracy of L-CC2 in describing singlet--triplet gaps has previously been assessed against a composite theoretical best-estimate (TBE) scheme for twelve triangulene molecules \cite{majumdar2025leveraging}. 
At the aug-cc-pVTZ level, L-CC2 achieved a mean absolute error (MAE) of $0.015$ eV with respect to the TBE values, demonstrating its accuracy for describing small
singlet--triplet energy differences in this benchmark.
Comparable accuracy was retained with the aug-cc-pVDZ basis set, with an MAE of $0.016$ eV, while significantly reducing the computational cost.
Molecules with $\dst<0$ are classified as reference INVEST systems, irrespective of the magnitude of inversion, whereas those with $\dst\geq0$ are classified as reference non-INVEST systems. 
According to this criterion, 99 of the 363 molecules exhibit inverted singlet--triplet ordering, while the remaining 264 exhibit non-inverted ordering.
Including both INVEST and non-INVEST molecules across three chemically distinct families enables a systematic assessment of not only the quantitative accuracy of the electronic-structure methods but also their ability to discriminate between inverted and conventional singlet--triplet ordering.
Furthermore, the benchmark's structural diversity provides a framework for investigating how singlet--triplet inversion depends on molecular topology and the relative importance of differential excited-state orbital relaxation.
Fig.~\ref{fig:tbi_composition} presents the dataset composition and distributions of the reference gaps.

\subsection{Computational details}

All frozen-orbital and relaxed-orbital $\Delta$SCF calculations were performed using PySCF
(version 2.14.0) \citep{sun2020recent}.
The XC functionals investigated include the 
local spin-density approximation (LSDA)~\cite{vosko1980accurate}, 
PBE \citep{perdew1996generalized},
PBE0 \citep{adamo1999toward},
B3LYP \citep{stephens1994ab},
LC-BLYP \citep{tawada2004long},
$\omega$B97M-V \citep{mardirossian2016omegab97m},
and \sk{}-1.1.
The conventional XC functionals were evaluated using LibXC \citep{lehtola2018recent}, whereas \sk{} calculations employed its restricted and unrestricted PySCF interfaces (\texttt{SkalaRKS} and \texttt{SkalaUKS}) \citep{skalaCode}.
The benchmark used the aug-cc-pVDZ basis set to ensure consistency with the L-CC2 reference data.
Trushin and K\"uhne \citep{trushin2026} examined the basis-set dependence of \sk{} excitation energies and singlet--triplet gaps using
aug-cc-pVTZ and aug-cc-pVQZ, reporting only minor differences in the gaps for their INVEST subset.
Calculations with \sk{} employed Skala 2026.9 and PyTorch 2.15.0+cpu within a Python 3.11.18 environment.
The pretrained \sk{}-1.1 functional (\texttt{skala-1.1-rev1.fun}) was obtained from the
official Hugging Face repository (\texttt{microsoft/skala-1.1}) and cached locally
for offline execution.
All \sk{} calculations were performed exclusively on CPUs, without GPU acceleration, on a heterogeneous high-performance computing cluster comprising Intel Xeon processors, including Xeon Platinum models.
The PyTorch backend was compiled with Intel oneAPI MKL 2024.2, MKL-DNN 3.13.3, and OpenMP 4.5 support.

The mixed-spin and triplet configurations were constructed by HOMO$\rightarrow$LUMO promotion
from the closed-shell ground-state electronic configuration.
Excited-state orbital optimization in the relaxed $\Delta$SCF calculations was performed using the initial maximum overlap method (IMOM)\citep{barca2018simple}.
Singlet energies were estimated through \textit{a posteriori} spin purification of the
mixed-spin energies.
We assessed the electronic character and spin contamination of the resulting excited-state solutions using frontier-orbital occupation projections and $\langle\hat{S}^2\rangle$ expectation values.
Numerical integration of the XC energy and potential employed atom-centered quadrature grids at PySCF level~5, with atomic-radius adjustment disabled and the density-dependent grid cutoff set to zero.
For $\omega$B97M-V, we evaluated the VV10 nonlocal correlation contribution using a separate level-3 grid.
Density fitting was not employed in the $\Delta$SCF calculations.
We set the SCF energy and orbital-gradient convergence thresholds to $10^{-9}$ and $10^{-5}$~a.u., respectively.
We omitted external dispersion corrections from the fixed-geometry excitation-energy calculations.

For comparison with the $\Delta$SCF results, vertical excitation energies were also computed
using the spin-component-scaled double-hybrid functional SCS-PBE-QIDH within the Tamm--Dancoff
approximation (TDA).
These calculations were performed using ORCA (version 6.1.1)
\citep{neese2012orca,neese2018software}, while the reference L-CC2 calculations were
performed using Molpro (version 2015.1) \citep{werner2015molpro}.

\subsection{Frozen- and relaxed-orbital $\Delta$SCF}

Starting from the closed-shell ground-state molecular orbitals (MOs), the mixed-spin ($M_S=0$) and high-spin ($M_S=1$) configurations are constructed by promoting a $\beta$ electron from an occupied spatial orbital $h$ to an unoccupied $\beta$ or $\alpha$ spin orbital associated with the spatial orbital $l$, respectively.
In the present study, $h$ and $l$ are restricted to the highest occupied molecular orbital (HOMO) and the lowest unoccupied molecular orbital (LUMO), respectively.
Hence, the calculated singlet--triplet gaps characterize the splitting associated with the HOMO$\rightarrow$LUMO excitation and do not necessarily correspond to the actual $S_1$--$T_1$ gap, as the lowest excited states may involve other orbital transitions,
mixtures of configurations, or substantial double-excitation character.

Since the mixed-spin determinant is not an eigenfunction of $\hat{S}^2$, we estimate the singlet energy using the multiplet-sum prescription \citep{ziegler1977calculation}.
The corresponding vertical excitation energies and singlet--triplet gap are given by
\begin{equation}
    \Delta E_S = 2E_M-E_T-E_0; \qquad
    \Delta E_T = E_T-E_0; \qquad
    \dst = 2(E_M-E_T),
    \label{eq:dscf_gap}
\end{equation}
where $E_0$, $E_M$, and $E_T$ denote the ground-state, mixed-spin, and triplet energies, respectively, and $\dst<0$ denotes inversion within the targeted HOMO$\rightarrow$LUMO excitation manifold.

In relaxed $\Delta$SCF calculations, the orbitals of the mixed-spin and triplet configurations are optimized independently, and the multiplet-sum spin-purification procedure is approximate.
In the frozen-orbital (FO) approach, both configurations are constructed from the same ground-state spatial MOs, with no excited-state orbital optimization.
Their total electron densities are therefore identical:
\begin{equation}
    n_M(\mathbf{r})=n_T(\mathbf{r})
    =n_0(\mathbf{r})-|\phi_h(\mathbf{r})|^2
    +|\phi_l(\mathbf{r})|^2,
    \label{eq:fo_total_density}
\end{equation}
where $n_0(\mathbf{r})$ denotes the closed-shell ground-state electron density.
In contrast, their spin densities, defined as $s(\mathbf{r})=n_\alpha(\mathbf{r})-n_\beta(\mathbf{r})$, differ:
\begin{equation}
    s_M(\mathbf{r}) =
    |\phi_h(\mathbf{r})|^2-|\phi_l(\mathbf{r})|^2;
    \qquad
    s_T(\mathbf{r}) =
    |\phi_h(\mathbf{r})|^2+|\phi_l(\mathbf{r})|^2.
    \label{eq:fo_spin_density}
\end{equation}
Hence, the two configurations possess distinct spin-dependent electronic descriptors despite sharing identical total electron densities and spatial orbitals.

Within the FO framework, the mixed-spin determinant is an equal-weight superposition of the corresponding singlet and $M_S=0$ triplet configuration state functions, with $\langle\hat{S}^2\rangle_M=1$ and $\langle\hat{S}^2\rangle_T=2$.
Although the multiplet-sum relation follows exactly from the spin symmetry of the electronic Hamiltonian within this common-orbital configuration space, applying it to energies obtained with approximate XC functionals remains an approximation.

Since the noninteracting kinetic, electron--nuclear, and Hartree energies are identical for the two frozen configurations, all non-XC contributions cancel in the singlet--triplet energy difference, yielding
\begin{equation}
    \dst^{\fo}
    =
    2\left(E_{\mathrm{XC},M}^{\fo}
    -E_{\mathrm{XC},T}^{\fo}\right).
    \label{eq:frozen_xc}
\end{equation}
Thus, within the FO framework, the predicted singlet--triplet ordering is governed entirely by
the differential spin-dependent XC energetics evaluated on common spatial orbitals.
This framework provides a particularly direct test of Hund's rule, as the singlet and triplet
configurations differ only in their spin coupling rather than in their spatial orbitals.

For exact exchange (EXX), the common-orbital singlet--triplet splitting reduces to
\begin{equation}
    \dst^{\mathrm{EXX}}=2K_{hl}\geq 0,
    \label{eq:hf_gap}
\end{equation}
where $K_{hl}$ is the exchange integral between the two singly occupied spatial orbitals.
The emergence of inversion within the FO-\sk{} framework is therefore particularly significant,
as the learned XC energetics alone are sufficient to overcome the exchange-driven triplet preference under the common-orbital conditions underlying the conventional interpretation of Hund's rule.

In contrast to the FO framework, independent optimization of the mixed-spin and triplet orbitals
introduces differential relaxation contributions to the singlet--triplet splitting.
Preferential stabilization of the mixed-spin configuration upon orbital relaxation favours
singlet--triplet inversion.
Comparing the frozen-orbital and relaxed gaps thus lets us examine the relative importance of learned spin-dependent XC energetics and differential excited-state orbital relaxation, as well as their dependence on molecular structure and topology.

Motivated by the cross-functional analysis of Trushin and K\"uhne \citep{trushin2026} and the
distinction between functional-driven and density-driven errors in ground-state DFT
\citep{kim2013}, we further investigate the dependence of frozen-orbital gaps on the underlying
ground-state MOs.
Hereafter, FO-\sk{}@\sk{} and FO-\sk{}@PBE denote frozen-orbital calculations in which the XC energies are evaluated using \sk{}-1.1 on configurations constructed from self-consistent \sk{}-1.1 and PBE ground-state orbitals, respectively.
Analogous notation is employed for other combinations of the energy-evaluating and
orbital-generating functionals.

By comparing FO-\sk{}@PBE with FO-PBE@PBE, the influence of the XC energy expression on
singlet--triplet ordering can be examined while retaining identical ground-state spatial orbitals.
Furthermore, comparison of FO-\sk{}@PBE with FO-\sk{}@\sk{} allows us to assess the sensitivity
of the learned spin-dependent XC energetics to the underlying ground-state electronic structure.
These cross-functional comparisons enable us to investigate whether \sk{} can uncover and exploit latent electronic-structure information encoded in the ground-state densities and orbitals generated by conventional density functionals.

\section{Results and Discussion}

\subsection{INVEST classification performance}

The ability of each method to identify inverted singlet--triplet (INVEST) systems is assessed against the L-CC2 reference by classifying molecules with
$\dst<0$ as INVEST and those with $\dst\geq0$ as non-INVEST.
The classification outcomes are categorized as true positives (TP, correctly identified INVEST systems), false negatives (FN, missed INVEST systems),
false positives (FP, spurious INVEST predictions), and true negatives (TN, correctly identified non-INVEST systems).

To account for the unequal representation of INVEST and non-INVEST systems, we primarily employ the balanced accuracy (BA) and Matthews correlation
coefficient (MCC) \citep{chicco2020}, defined as
\begin{equation}
    \mathrm{BA} = \frac{1}{2}
    \left(\frac{TP}{TP+FN}+\frac{TN}{TN+FP}\right),
\end{equation}
and
\begin{equation}
    \mathrm{MCC} =
    \frac{TP \times TN-FP \times FN}
    {\sqrt{(TP+FP)(TP+FN)(TN+FP)(TN+FN)}}.
\end{equation}
While BA assigns equal weight to the identification of INVEST and non-INVEST systems, MCC measures the agreement between the predicted and reference
classifications using all four classification outcomes.
A classifier that assigns all molecules to a single class (either INVEST or non-INVEST) yields a BA of 0.5, irrespective of the relative populations of
the two reference classes, provided both classes are present. 
This value also corresponds to the expected BA of a random classifier and thus
constitutes a chance-level baseline for assessing discriminative ability.
The MCC is undefined for such constant predictions. 

\begin{figure}[!htbp]
    \centering
    \includegraphics[width=\linewidth]
    {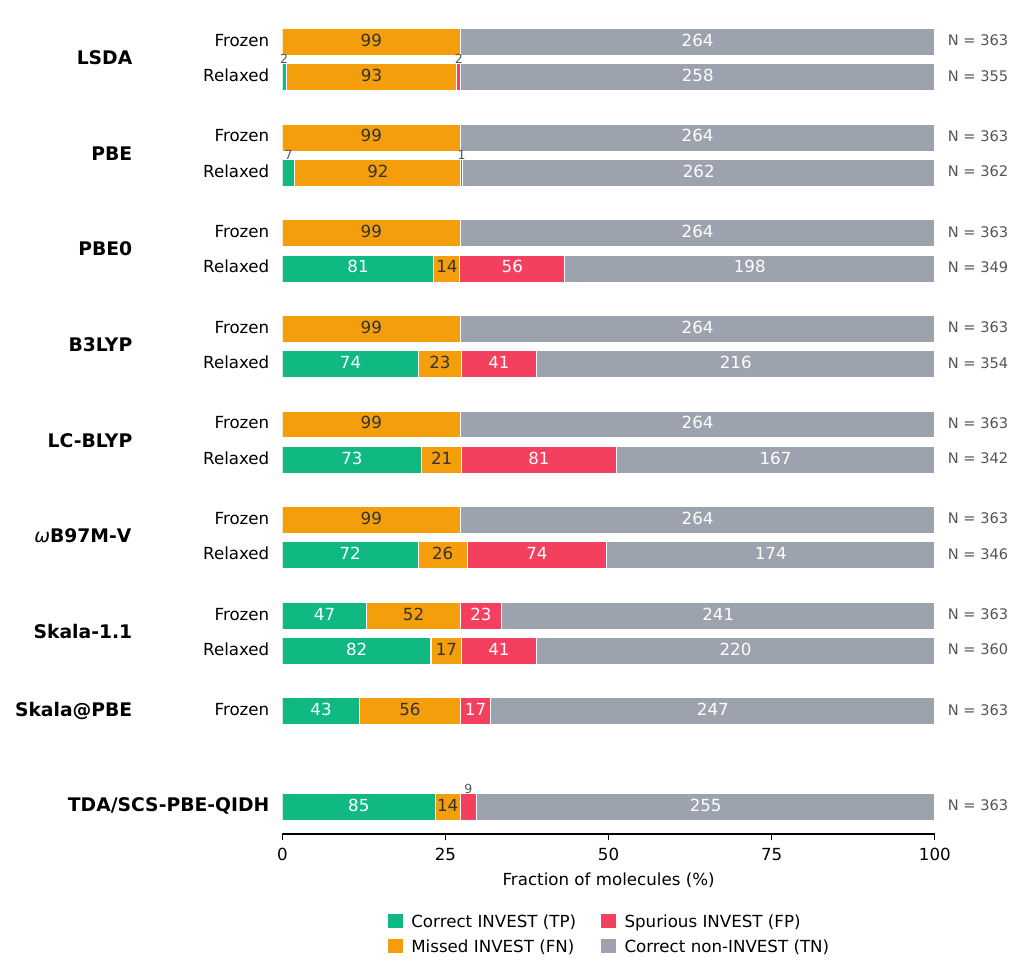}
    \caption{
    Classification of inverted singlet--triplet (INVEST) systems using frozen- and relaxed-orbital $\Delta$SCF calculations relative to L-CC2
    reference data.
    Green, yellow, red, and grey segments denote true positives, false negatives, false positives, and true negatives, respectively.
    Reference INVEST systems are defined by $\dst=E(S_1)-E(T_1)<0$, whereas the $\Delta$SCF predictions are based on the targeted
    HOMO$\rightarrow$LUMO configurations. 
    Each bar is normalized to the number of valid calculations, excluding unconverged UKS solutions in the relaxed-orbital protocol. 
    Absolute molecular counts are indicated within the corresponding segments.
    }
    \label{fig:tbi_classification}
\end{figure}

Figure~\ref{fig:tbi_classification} compares the classification outcomes obtained with the frozen-and relaxed-orbital protocols, while
Table~\ref{tab:invest_classification} summarizes the corresponding quantitative statistics.
For the relaxed-orbital protocol, molecules for which the UKS calculations of either the mixed-spin or triplet configuration failed to converge were
excluded from the analysis.
The number of valid molecular systems is reported explicitly for each method, since these convergence failures lead to differences in the size and
composition of the evaluated molecular subsets.
Hence, comparisons across method-specific subsets should be distinguished from comparisons over a common molecular subset.

\begin{table}[htbp]
\centering
\small
\caption{
INVEST classification statistics for frozen- and relaxed-orbital
$\Delta$SCF calculations relative to L-CC2 reference data.
TDA/SCS-PBE-QIDH is included as an independent comparison method.
TP, FN, FP, and TN denote true positives, false negatives,
false positives, and true negatives, respectively.
BA and MCC denote balanced accuracy and Matthews correlation
coefficient, respectively.
$N$ denotes the number of molecular systems included in the
analysis for each method and protocol.
FO and Rel denote frozen- and relaxed-orbital protocols,
respectively.
Dashes indicate undefined quantities.
}
\label{tab:invest_classification}
\begin{tabular}{llrrrrrrr}
\toprule
Method & Protocol & TP & FN & FP & TN & BA & MCC & $N$ \\
\midrule
LSDA & FO  & 0 & 99 & 0 & 264 & 0.500 & -- & 363 \\
     & Rel & 2 & 93 & 2 & 258 & 0.507 & 0.056 & 355 \\
\addlinespace
PBE & FO  & 0 & 99 & 0 & 264 & 0.500 & -- & 363 \\
    & Rel & 7 & 92 & 1 & 262 & 0.533 & 0.203 & 362 \\
\addlinespace
PBE0 & FO  & 0  & 99 & 0  & 264 & 0.500 & -- & 363 \\
     & Rel & 81 & 14 & 56 & 198 & 0.816 & 0.576 & 349 \\
\addlinespace
B3LYP & FO  & 0  & 99 & 0  & 264 & 0.500 & -- & 363 \\
      & Rel & 74 & 23 & 41 & 216 & 0.802 & 0.575 & 354 \\
\addlinespace
LC-BLYP & FO  & 0  & 99 & 0  & 264 & 0.500 & -- & 363 \\
        & Rel & 73 & 21 & 81 & 167 & 0.725 & 0.404 & 342 \\
\addlinespace
$\omega$B97M-V
        & FO  & 0  & 99 & 0  & 264 & 0.500 & -- & 363 \\
        & Rel & 72 & 26 & 74 & 174 & 0.718 & 0.398 & 346 \\
\addlinespace
\sk{}-1.1
        & FO  & 47 & 52 & 23 & 241 & 0.694 & 0.438 & 363 \\
        & Rel & 82 & 17 & 41 & 220 & 0.836 & 0.632 & 360 \\
\midrule
SCS-PBE-QIDH
        & TDA & 85 & 14 & 9 & 255 & 0.912 & 0.838 & 363 \\
\bottomrule
\end{tabular}
\end{table}

Within the frozen-orbital approximation, all conventional XC functionals investigated here predict non-negative singlet--triplet gaps for all 363 molecules, yielding a BA of 0.5. 
Thus, although they correctly identify all 264 reference non-INVEST systems, none of these functionals shows any discriminative ability for singlet--triplet inversion within the FO framework.

In striking contrast, FO-\sk{} correctly identifies 47 of the 99 reference INVEST systems while incorrectly predicting inversion for 23 of the
264 reference non-INVEST systems, yielding a BA of 69.4\% and an MCC of 0.438.
The corresponding sensitivity (TP rate) and specificity (TN rate) are 47.5\% and 91.3\%,
respectively.
Of the 70 molecules predicted to exhibit inversion, 47 are reference INVEST systems,
corresponding to a precision of 67.1\%.
Given that reference INVEST systems constitute only 27.3\% of the complete dataset, the FO-\sk{} predictions represent an approximately 2.46-fold enrichment of INVEST systems relative to their prevalence in the benchmark.

As established in Section~2.3, singlet--triplet inversion within the FO framework originates entirely from the differential spin-dependent
XC energetics of the mixed-spin and high-spin configurations constructed from common spatial orbitals.
The contrasting behaviour of \sk{} and the conventional XC functionals is therefore particularly significant in the context of Hund's rule.
The learned XC energy expression of \sk{} can overcome the conventional exchange-driven triplet preference for a substantial fraction
of the reference INVEST systems, without any excited-state orbital optimization.

Excited-state orbital relaxation markedly alters the classification performance of the conventional XC functionals.
The local and semilocal functionals LSDA and PBE remain largely unsuccessful in recovering reference INVEST systems, yielding BAs of
50.7\% and 53.3\%, respectively.
In contrast, the global hybrid functionals PBE0 and B3LYP yield substantially improved classification performance, with BAs of
81.6\% and 80.2\%, respectively.
This improvement is consistent with the role of exact exchange in facilitating spin polarization and differential orbital relaxation in unrestricted $\Delta$SCF calculations.

The range-separated hybrid functionals LC-BLYP and $\omega$B97M-V also recover a substantial fraction of the reference INVEST systems upon
orbital relaxation.
However, their relatively large numbers of false-positive predictions result in lower BAs
of 72.5\% and 71.8\%, respectively, compared with the global hybrid functionals.
These results demonstrate that an increased propensity towards predicting inversion does not necessarily translate into improved discrimination
between INVEST and non-INVEST systems.

For \sk{}, excited-state orbital relaxation increases the BA from 69.4\% to 83.6\% and the MCC from 0.438 to 0.632, yielding the highest values of both classification metrics among the $\Delta$SCF protocols investigated.
Sensitivity increases substantially from 47.5\% to 82.8\%, whereas specificity decreases from 91.3\% to 84.3\%.
Notably, the precision remains nearly unchanged (67.1\% and 66.7\% for the frozen- and relaxed-orbital protocols, respectively),
indicating that the enhanced recovery of reference INVEST systems is accompanied by additional spurious inversion predictions.

Among all the electronic-structure protocols investigated, TDA/SCS-PBE-QIDH yields the highest classification performance, with a BA of 91.2\% and an MCC of 0.838. It correctly identifies 85 of the 99 reference INVEST systems while incorrectly predicting inversion for only nine reference non-INVEST systems.
Its superior classification performance is consistent with the importance of differential electron correlation in governing singlet--triplet
inversion and the ability of double-hybrid functionals to incorporate perturbative doubles contributions to the excitation energies.

An important consideration in interpreting the $\Delta$SCF classification results is the restriction to HOMO$\rightarrow$LUMO-targeted
configurations.
As discussed in Section~2.3, the corresponding singlet and triplet solutions need not always represent the lowest excited states of the respective spin multiplicities.
Garner et al.\ \citep{garner2023double} demonstrated a related situation for $s$-indacene derivatives, where a higher-order Hund's-rule violation involving the $S_1$ and $T_2$ states originates from a HOMO$-1\rightarrow$LUMO excitation, while a distinct HOMO$\rightarrow$LUMO triplet state lies lower in energy.
Consequently, discrepancies between the $\Delta$SCF and L-CC2 classifications may reflect differences in the electronic character and ordering of the states being compared, in addition to deficiencies in the XC functional
and the approximate spin-purification procedure.

\begin{figure}[htbp]
    \centering
    \includegraphics[width=0.95\linewidth]
    {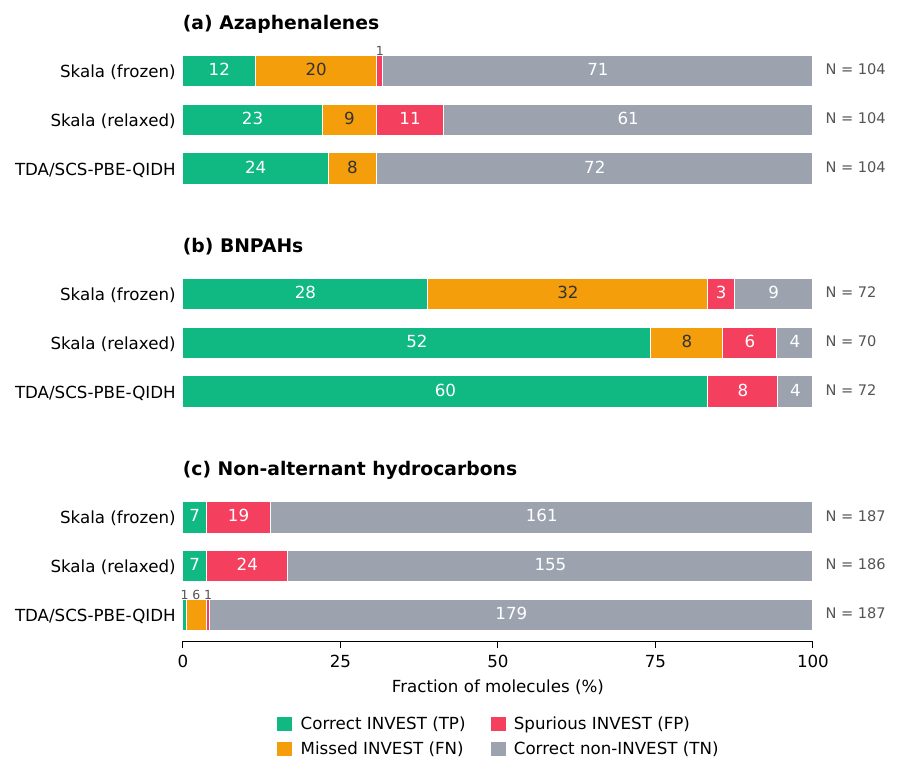}
    \caption{
    Molecular family-resolved INVEST classification using frozen- and relaxed-orbital $\Delta$SCF calculations with \sk{}-1.1 and TDA/SCS-PBE-QIDH,
    relative to L-CC2 reference data.
    Green, yellow, red, and grey segments denote true positives, false negatives, false positives, and true negatives, respectively.
    Absolute molecular counts are indicated within the corresponding segments.
    }
    \label{fig:tbi_categorywise}
\end{figure}

To investigate whether the classification performance of \sk{} is transferable across different chemical environments, Fig.~\ref{fig:tbi_categorywise} presents a molecular family-resolved analysis of FO-\sk{},
relaxed \sk{}, and TDA/SCS-PBE-QIDH.
The three molecular families differ substantially in their prevalence of reference INVEST systems and in the structural characteristics associated
with singlet--triplet inversion.

Of particular interest is the recovery of all seven reference INVEST non-alternant hydrocarbons by FO-\sk{}, in contrast to its incomplete
recovery of reference INVEST systems among the azaphenalenes and BNPAHs.
This variation in classification performance across molecular families raises the question of whether frozen-orbital inversion is associated with specific structural and topological features of the molecules.

While the present analysis establishes the ability of \sk{} to discriminate between inverted and conventional singlet--triplet ordering, classification alone does not reveal whether the functional accurately reproduces
the magnitude of the gaps or the underlying excitation energies.
We therefore first examine the quantitative accuracy of the calculated energies before investigating the structural and topological selectivity of frozen-orbital inversion.

\subsection{Quantitative assessment of excitation energies and singlet--triplet gaps}

Beyond identifying INVEST systems, it is important to assess the ability of each method to reproduce the magnitude of the singlet--triplet gaps and the
underlying excitation energies.
The quantitative performance is evaluated using the mean signed error (MSE), mean absolute error (MAE), standard deviation of the error (SDE), and
squared Pearson correlation coefficient ($R^2$), with the signed error defined as $E_i^{\mathrm{method}}-E_i^{\mathrm{L-CC2}}$.
While the MSE characterizes systematic bias, the MAE and SDE quantify error magnitude and dispersion, respectively.
The $R^2$ statistic measures the strength of the linear association between the calculated and reference values.

\begin{table*}[htbp]
\centering
\small
\caption{
Statistical comparison of calculated singlet and triplet 
excitation energies and singlet--triplet energy gaps with 
L-CC2 reference values for the complete dataset and the 
reference INVEST subset. MSE, MAE, and SDE denote the mean 
signed error, mean absolute error, and standard deviation 
of the error, respectively, expressed in eV. $R^2$ denotes 
the squared Pearson correlation coefficient, and $N$ is the 
number of valid calculations. FO and Rel denote frozen- 
and relaxed-orbital protocols, respectively.
}
\label{tab:energy_statistics}
\setlength{\tabcolsep}{3pt}
\renewcommand{\arraystretch}{1.15}
\resizebox{\textwidth}{!}{%
\begin{tabular}{llr*{12}{r}}
\toprule
 & & & 
\multicolumn{4}{c}{Singlet excitation energy} & 
\multicolumn{4}{c}{Triplet excitation energy} & 
\multicolumn{4}{c}{Singlet--triplet gap} \\
\cmidrule(lr){4-7}
\cmidrule(lr){8-11}
\cmidrule(lr){12-15}
Method & Protocol & $N$ & 
MSE & MAE & SDE & $R^2$ & 
MSE & MAE & SDE & $R^2$ & 
MSE & MAE & SDE & $R^2$ \\
\midrule
\multicolumn{15}{l}{\textbf{(a) Complete dataset}} \\
\addlinespace
LSDA & Rel & 355 & -0.310 & 0.356 & 0.337 & 0.680 
& -0.214 & 0.231 & 0.183 & 0.847 
& -0.096 & 0.211 & 0.251 & 0.372 \\
PBE & Rel & 362 & -0.345 & 0.365 & 0.294 & 0.772 
& -0.266 & 0.269 & 0.159 & 0.893 
& -0.079 & 0.168 & 0.201 & 0.702 \\
PBE0 & Rel & 349 & -0.270 & 0.275 & 0.146 & 0.943 
& -0.199 & 0.201 & 0.086 & 0.966 
& -0.071 & 0.126 & 0.148 & 0.823 \\
B3LYP & Rel & 354 & -0.265 & 0.268 & 0.156 & 0.945 
& -0.192 & 0.193 & 0.079 & 0.973 
& -0.074 & 0.108 & 0.122 & 0.843 \\
LC-BLYP & Rel & 342 & -0.087 & 0.294 & 0.381 & 0.729 
& -0.052 & 0.119 & 0.151 & 0.936 
& -0.035 & 0.323 & 0.442 & 0.572 \\
$\omega$B97M-V & Rel & 346 
& 0.016 & 0.231 & 0.360 & 0.756 
& 0.033 & 0.120 & 0.230 & 0.868 
& -0.017 & 0.280 & 0.397 & 0.566 \\
\addlinespace
\sk{}-1.1 & FO & 363 
& 0.556 & 0.659 & 0.691 & 0.062 
& 0.743 & 0.743 & 0.543 & 0.195 
& -0.187 & 0.225 & 0.247 & 0.632 \\
 & Rel & 360 
& -0.139 & 0.195 & 0.211 & 0.892 
& 0.042 & 0.065 & 0.069 & 0.980 
& -0.180 & 0.196 & 0.193 & 0.755 \\
\addlinespace
SCS-PBE-QIDH & TDA & 363 
& 0.088 & 0.093 & 0.057 & 0.992 
& 0.034 & 0.052 & 0.065 & 0.981 
& 0.054 & 0.089 & 0.089 & 0.962 \\
\midrule
\multicolumn{15}{l}{\textbf{(b) INVEST subset}} \\
\addlinespace
LSDA & Rel & 95 
& 0.034 & 0.090 & 0.105 & 0.938 
& -0.094 & 0.138 & 0.147 & 0.923 
& 0.128 & 0.134 & 0.100 & 0.031 \\
PBE & Rel & 99 
& -0.036 & 0.092 & 0.110 & 0.927 
& -0.140 & 0.153 & 0.125 & 0.948 
& 0.105 & 0.108 & 0.087 & 0.000 \\
PBE0 & Rel & 95 
& -0.181 & 0.181 & 0.115 & 0.932 
& -0.117 & 0.119 & 0.062 & 0.984 
& -0.064 & 0.078 & 0.078 & 0.754 \\
B3LYP & Rel & 97 
& -0.126 & 0.133 & 0.101 & 0.958 
& -0.115 & 0.119 & 0.071 & 0.986 
& -0.011 & 0.039 & 0.048 & 0.750 \\
LC-BLYP & Rel & 94 
& -0.225 & 0.262 & 0.225 & 0.698 
& -0.054 & 0.082 & 0.083 & 0.966 
& -0.171 & 0.244 & 0.262 & 0.514 \\
$\omega$B97M-V & Rel & 98 
& -0.077 & 0.153 & 0.181 & 0.794 
& 0.034 & 0.071 & 0.088 & 0.963 
& -0.111 & 0.177 & 0.200 & 0.601 \\
\addlinespace
\sk{}-1.1 & FO & 99 
& 1.213 & 1.213 & 0.660 & 0.004 
& 1.156 & 1.156 & 0.676 & 0.008 
& 0.057 & 0.060 & 0.049 & 0.050 \\
 & Rel & 99 
& 0.065 & 0.092 & 0.081 & 0.958 
& 0.060 & 0.069 & 0.060 & 0.986 
& 0.005 & 0.039 & 0.055 & 0.163 \\
\addlinespace
SCS-PBE-QIDH & TDA & 99 
& 0.045 & 0.059 & 0.053 & 0.986 
& 0.064 & 0.074 & 0.074 & 0.969 
& -0.019 & 0.070 & 0.091 & 0.002 \\
\bottomrule
\end{tabular}%
}
\end{table*}

\begin{figure}[htbp]
    \centering
    \includegraphics[width=1.0\linewidth]
    {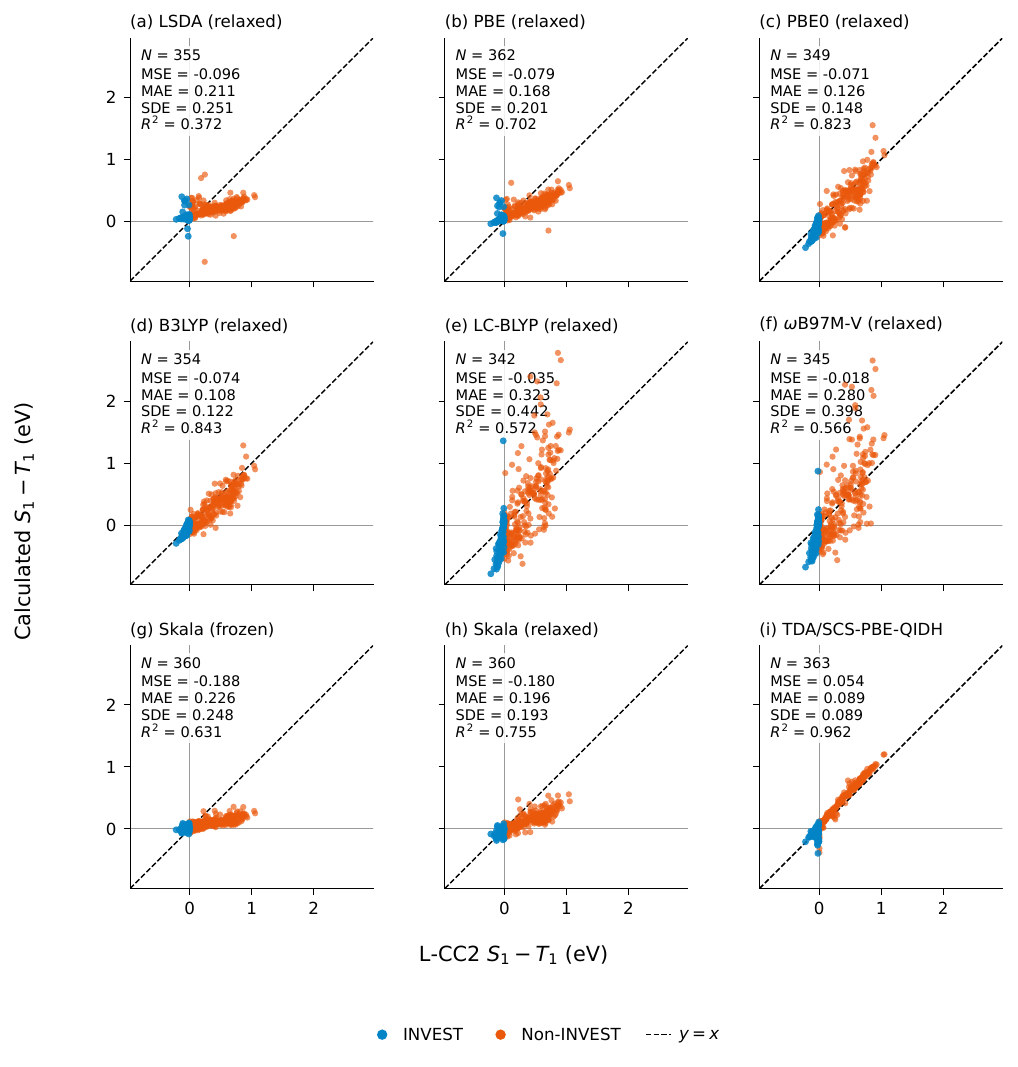}
    \caption{
    Comparison of calculated singlet--triplet energy gaps 
    with L-CC2 reference values for the complete molecular 
    dataset. Blue and orange points represent reference 
    INVEST and non-INVEST systems, respectively. The dashed 
    diagonal indicates perfect agreement with the reference 
    values, while the horizontal and vertical zero lines 
    delimit the four classification outcomes. Statistical 
    quantities are defined as in 
    Table~\ref{tab:energy_statistics}.
    }
    \label{fig:scatter_stg_all}
\end{figure}

Figure~\ref{fig:scatter_stg_all} compares the calculated singlet--triplet gaps with the L-CC2 reference values across the complete dataset, with the corresponding error statistics summarized in Table~\ref{tab:energy_statistics}(a).
Among the methods investigated, TDA/SCS-PBE-QIDH agrees most closely with L-CC2, yielding an MAE of 0.089~eV and an $R^2$ of 0.962.
Among the $\Delta$SCF approaches considered here, B3LYP exhibits the lowest gap MAE (0.108~eV), followed by PBE0 (0.126~eV).
The range-separated hybrid functionals LC-BLYP and $\omega$B97M-V exhibit considerably larger MAEs and SDEs despite their relatively small MSEs, indicating substantial cancellation of positive and negative errors across the dataset.

For \sk{}, the gap MAE decreases from 0.225 to 0.196~eV upon orbital relaxation, while $R^2$ increases from 0.632 to 0.755.
However, the systematic underestimation of the gaps remains largely unchanged, with MSEs of $-0.187$ and $-0.180$~eV for the frozen- and relaxed-orbital protocols, respectively.
Thus, orbital relaxation improves the correlation with the reference gaps and reduces the dispersion of the errors without substantially correcting
the overall negative bias.

It is worth noting that, despite exhibiting the highest balanced classification accuracy among the $\Delta$SCF protocols investigated, relaxed \sk{} does not
yield the lowest gap MAE across the complete dataset.
This distinction shows that accurate classification of singlet--triplet ordering and quantitative reproduction of gap magnitudes measure functional performance differently.
The systematic underestimation of the gaps by \sk{} is particularly relevant here, as it may facilitate recovery of reference INVEST systems while also introducing spurious inversions.

\begin{figure}[htbp]
    \centering
    \includegraphics[width=1.0\linewidth]
    {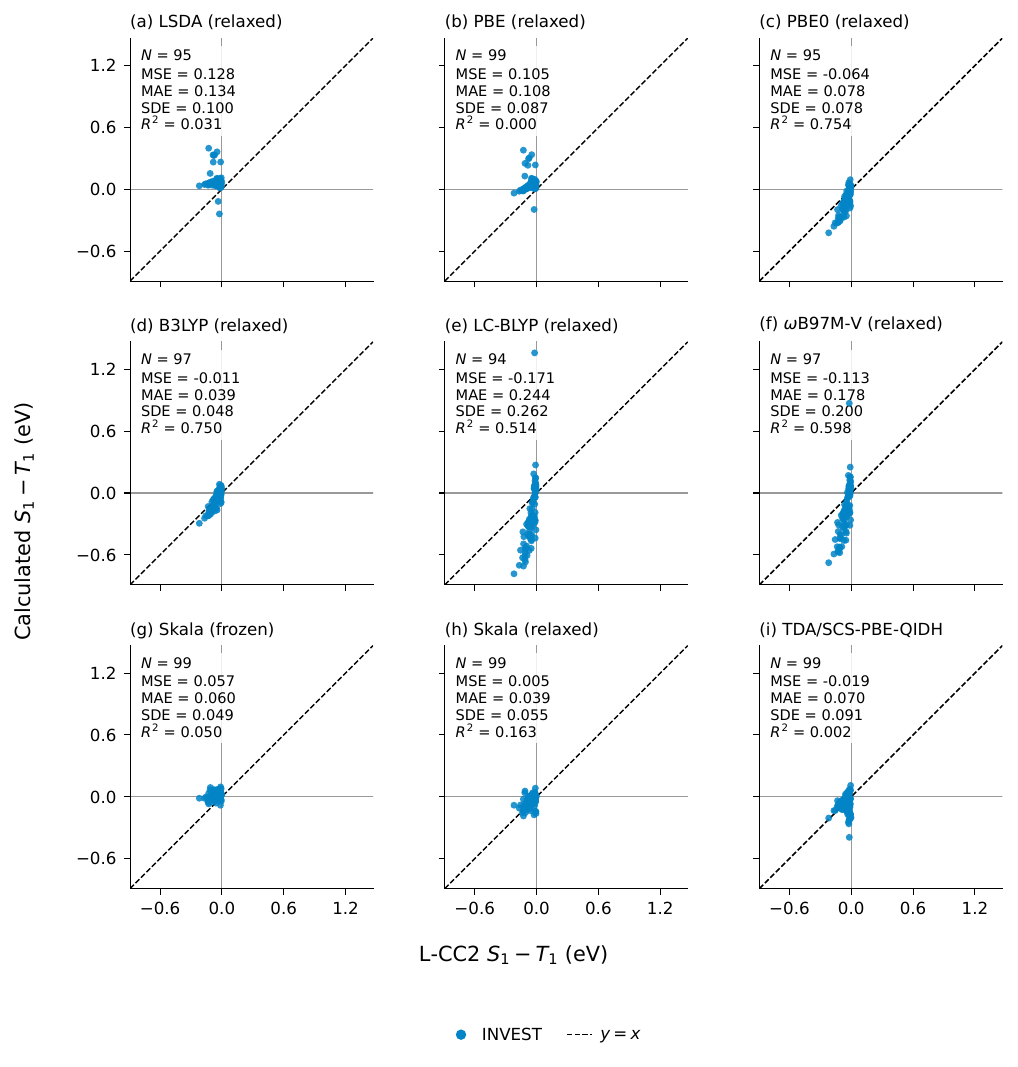}
    \caption{
    Comparison of calculated singlet--triplet energy gaps with L-CC2 reference values for the INVEST subset,  defined by $\dst^{\mathrm{L-CC2}}<0$. 
    Points below the horizontal zero line correspond to correctly predicted inversions, whereas those on or above it correspond to missed inversions. 
    The dashed diagonal indicates perfect agreement with the reference values. 
    Statistical quantities are defined as in Table~\ref{tab:energy_statistics}.
    }
    \label{fig:scatter_stg_invest}
\end{figure}

Since the complete dataset is dominated by non-INVEST systems, the overall error statistics do not necessarily reflect performance within the regime of inverted singlet--triplet gaps. Figure~\ref{fig:scatter_stg_invest} and Table~\ref{tab:energy_statistics}(b) therefore present 
a separate analysis of the reference INVEST subset.

Within this subset, the performance of the different methods changes considerably. Both LSDA and PBE exhibit positive systematic biases, with gap MSEs of 0.128 and 
0.105~eV, respectively, consistent with their limited ability to recover inversion. 
In contrast, LC-BLYP and $\omega$B97M-V substantially underestimate the gaps, with MSEs of $-0.171$ and $-0.111$~eV, respectively.

Relaxed \sk{} and B3LYP yield the lowest gap MAEs (0.039~eV for both methods to the reported precision), followed by FO-\sk{} (0.060~eV) and TDA/SCS-PBE-QIDH (0.070~eV). 
Orbital relaxation reduces the systematic bias of \sk{} from 0.057 to 0.005~eV, resulting in nearly unbiased gap predictions within the INVEST subset. 
This contrasts with the substantial negative bias observed for the complete dataset.

Despite its small MAE and nearly vanishing MSE,  relaxed \sk{} exhibits a relatively weak correlation with the reference INVEST gaps ($R^2=0.163$), compared 
with B3LYP ($R^2=0.750$) and PBE0 ($R^2=0.754$).
Similarly, the strong correlation observed for TDA/SCS-PBE-QIDH across the complete dataset 
($R^2=0.962$) is almost entirely lost within the INVEST subset ($R^2=0.002$). 
These results highlight the distinction between reproducing the magnitude of small negative gaps and resolving their molecular variation. 
The correlation coefficients must also  be interpreted in light of the narrower range of 
reference gaps within the INVEST subset.

\begin{figure}[htbp]
    \centering
    \includegraphics[width=\linewidth]
    {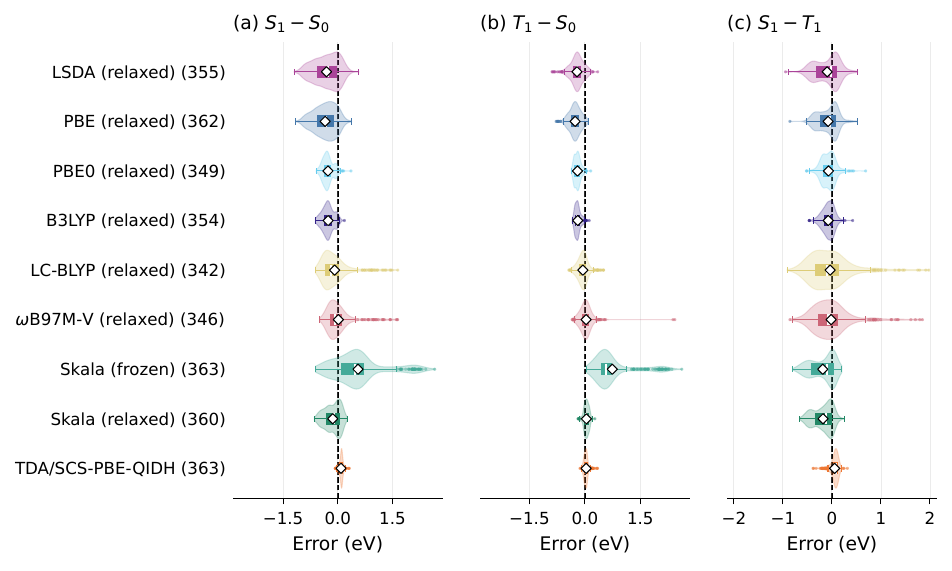}
    \caption{
    Distributions of signed errors in the singlet
    excitation energies, triplet excitation energies,
    and singlet--triplet gaps relative to L-CC2 for
    the complete molecular dataset.
    The violin plots represent the estimated
    probability density of the errors, while the
    embedded boxplots indicate the median,
    interquartile range, whiskers, and outliers.
    White diamonds denote the mean signed errors,
    and vertical dashed lines indicate zero error.
    The number of valid calculations for each
    method is given in parentheses.
    }
    \label{fig:error_distribution_all}
\end{figure}

\begin{figure}[htbp]
    \centering
    \includegraphics[width=\linewidth]
    {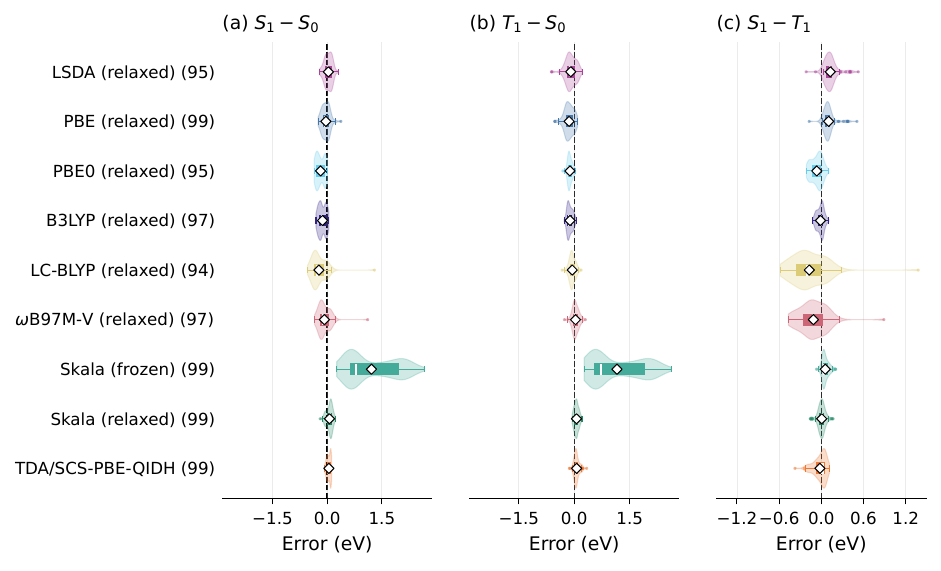}
    \caption{
    Distributions of signed errors in the singlet
    excitation energies, triplet excitation energies,
    and singlet--triplet gaps relative to L-CC2 for
    the reference INVEST subset, defined by
    $\dst^{\mathrm{L-CC2}}<0$.
    All graphical conventions follow
    Fig.~\ref{fig:error_distribution_all}.
    }
    \label{fig:error_distribution_invest}
\end{figure}

To examine the origin of the errors in the predicted singlet--triplet gaps, Figs.~\ref{fig:error_distribution_all} and \ref{fig:error_distribution_invest} compare
the distributions of signed errors in the individual excitation energies and their differences for the complete dataset and the reference INVEST subset, respectively.
Since $\dst=\Delta E_S-\Delta E_T$, the corresponding
gap error is given by
\begin{equation}
    \epsilon_{\mathrm{ST}}=\epsilon_S-\epsilon_T.
    \label{eq:gap_error}
\end{equation}
For a common set of molecules, the systematic bias and variance of the gap errors are therefore given by
\begin{eqnarray}
    \mathrm{MSE}_{\mathrm{ST}}
    &=& \mathrm{MSE}_S-\mathrm{MSE}_T, \nonumber \\
    \mathrm{SDE}_{\mathrm{ST}}^2
    &=& \mathrm{SDE}_S^2+\mathrm{SDE}_T^2
    -2\,\mathrm{Cov}(\epsilon_S,\epsilon_T).
\end{eqnarray}
Thus, the accuracy of the predicted singlet--triplet
gaps depends on both the differential systematic bias
and the covariance between the errors in the
individual excitation energies.

Error cancellation is particularly important for FO-\sk{}.
As shown in Fig.~\ref{fig:error_distribution_all}, the frozen-orbital protocol substantially overestimates both the singlet and triplet excitation energies
across the complete dataset, with MSEs of 0.556 and 0.743~eV, respectively.
Nevertheless, the resulting gap MAE (0.225~eV) is considerably smaller than the MAEs of the
individual excitation energies.
This behaviour becomes even more pronounced within the reference INVEST subset
(Fig.~\ref{fig:error_distribution_invest}), where the singlet and triplet excitation energies
exhibit MAEs of 1.213 and 1.156~eV, respectively, while the gap MAE is only 0.060~eV.
The substantially smaller SDE of the gaps compared with those of the individual excitation energies indicates strong correlation between the errors in the two excitation energies.
The relatively small gap errors obtained with FO-\sk{} therefore originate predominantly from
the cancellation of large and strongly correlated errors rather than from an accurate description of the individual excitation energies.

Orbital relaxation substantially improves the description of both excitation energies.
Across the complete dataset (Fig.~\ref{fig:error_distribution_all}), the singlet and triplet excitation-energy MAEs decrease from 0.659 and 0.743~eV to 0.195 and 0.065~eV, respectively.
Among the $\Delta$SCF protocols investigated, relaxed \sk{} yields the lowest MAEs for both
singlet and triplet excitation energies.
In particular, the triplet excitation energies exhibit an MAE approaching that of
TDA/SCS-PBE-QIDH (0.052~eV) and a comparable $R^2$ of 0.980.
However, the systematic underestimation of the singlet excitation energies and the slight
overestimation of the triplet excitation energies result in a persistent negative bias in the
predicted singlet--triplet gaps.

A contrasting behaviour is observed within the INVEST subset (Fig.~\ref{fig:error_distribution_invest}).
Orbital relaxation reduces the singlet and triplet excitation-energy MAEs of \sk{} to 0.092 and
0.069~eV, respectively, with corresponding $R^2$ values of 0.958 and 0.986.
Moreover, both excitation energies exhibit similar positive systematic biases (0.065 and
0.060~eV), yielding a nearly vanishing MSE of 0.005~eV for the singlet--triplet gaps.
Unlike the frozen-orbital results, the small gap errors obtained with relaxed \sk{} are
therefore accompanied by a substantially improved description of the individual excitation energies.

The comparison between Figs.~\ref{fig:error_distribution_all}
and \ref{fig:error_distribution_invest} thus reveals a pronounced dependence of the systematic errors of \sk{} on the reference singlet--triplet ordering.
While the functional systematically underestimates the gaps across the complete dataset, its
relaxed-orbital predictions are nearly unbiased within the INVEST subset.
Furthermore, the small gap errors obtained with FO-\sk{} and relaxed \sk{} arise from substantially different descriptions of the individual excitation energies.

Overall, the quantitative analysis demonstrates that the ability to recover singlet--triplet
inversion is not necessarily accompanied by an accurate description of the individual excitation
energies or the molecular variation of the gaps.
Nevertheless, the above-chance classification performance of FO-\sk{}, established in the
preceding subsection, motivates an investigation of whether the occurrence of frozen-orbital
inversion follows chemically meaningful structural and topological trends despite its weak correlation with the reference INVEST gaps.

\subsection{Structural and topological selectivity of frozen-orbital \sk{}}

Although FO-\sk{} exhibits a relatively small gap MAE of 0.060~eV for the reference INVEST subset, its squared Pearson correlation coefficient is only 0.050 (Table~\ref{tab:energy_statistics}).
However, its balanced classification accuracy of 69.4\% across the complete dataset indicates
substantial above-chance discrimination between INVEST and non-INVEST systems.
These observations raise the question of whether frozen-orbital inversion follows chemically meaningful structural and topological trends, despite its weak correlation with the reference INVEST gaps.
To address this question, we examine the structural characteristics of molecules in which inversion is recovered, with and without excited-state orbital relaxation, across the three molecular families.
\begin{figure}[!htbp]
    \centering
    \includegraphics[width=\linewidth]
    {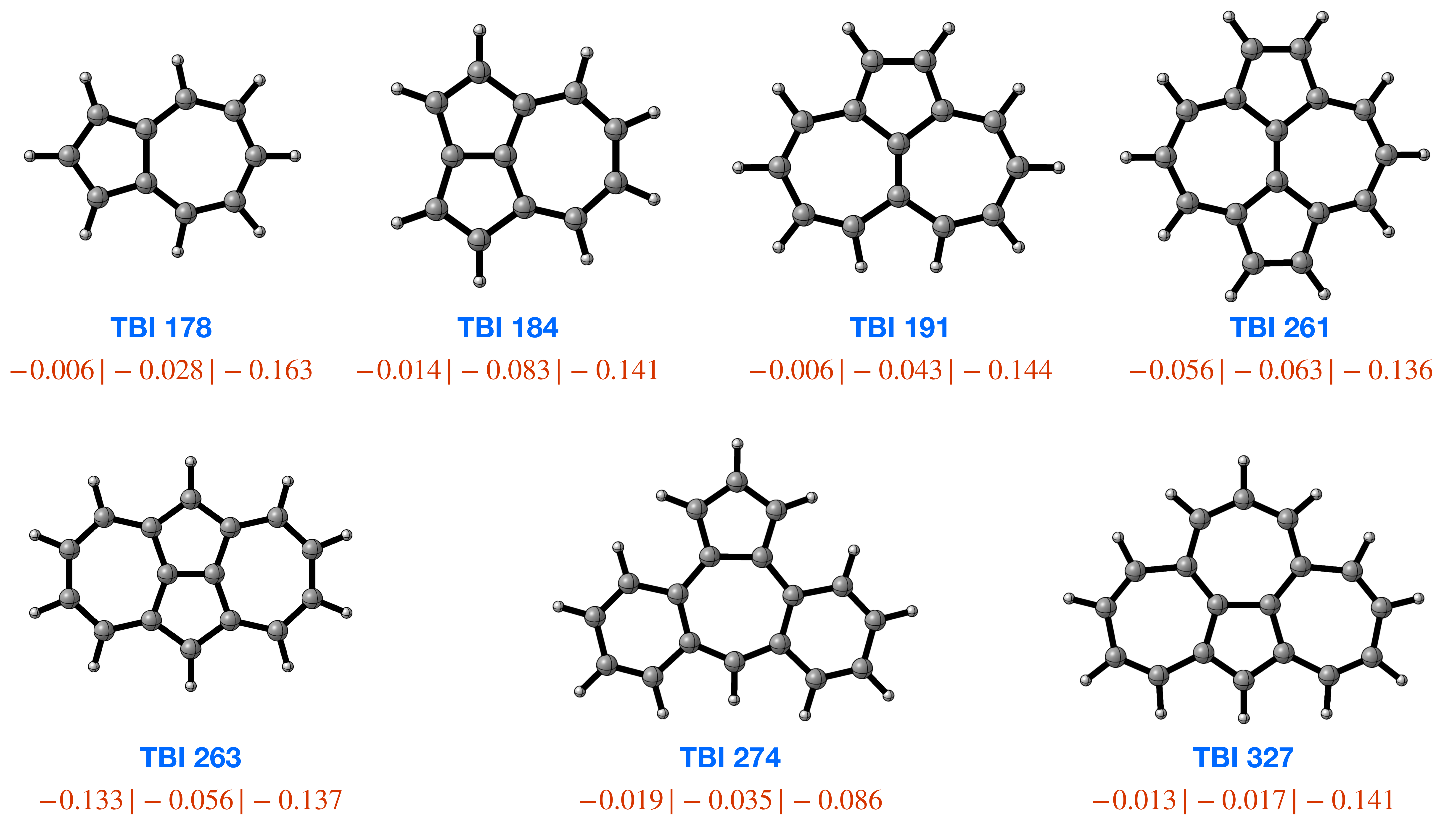}
    \caption{
    Molecular structures of all seven reference INVEST non-alternant hydrocarbons (NAHs) among the 187 NAHs in the \tbi{} dataset.
    All seven molecules are correctly identified by frozen-orbital \sk{}-1.1 using either PBE or
    self-consistent \sk{}-1.1 ground-state orbitals.
    The three values below each structure denote the singlet--triplet gaps (in eV) obtained from
    L-CC2, FO-\sk{}@\sk{}, and relaxed-orbital \sk{}, respectively.
    }
    \label{fig:nah}
\end{figure}

Among the non-alternant hydrocarbons, FO-\sk{} correctly identifies all seven reference INVEST
molecules, whose structures are presented in Fig.~\ref{fig:nah}.
Despite their structural diversity, inversion is consistently recovered without excited-state
orbital relaxation using ground-state orbitals generated by either PBE or \sk{}.

A markedly different behaviour emerges for the azaphenalenes, for which the occurrence of
singlet--triplet inversion is sensitive to the nitrogen substitution pattern within the
phenalene framework.
In particular, nitrogen substitution at positions 2, 5, and 8 is associated with topological charge destabilization\citep{majumdar2024influence,majumdar2026insights}.
To examine whether the learned XC energetics of \sk{} distinguish these topological environments, we partition the 104 azaphenalenes based on the absence or presence of nitrogen substitution at these positions.
\begin{figure}[htbp]
    \centering
    \includegraphics[width=\linewidth]
    {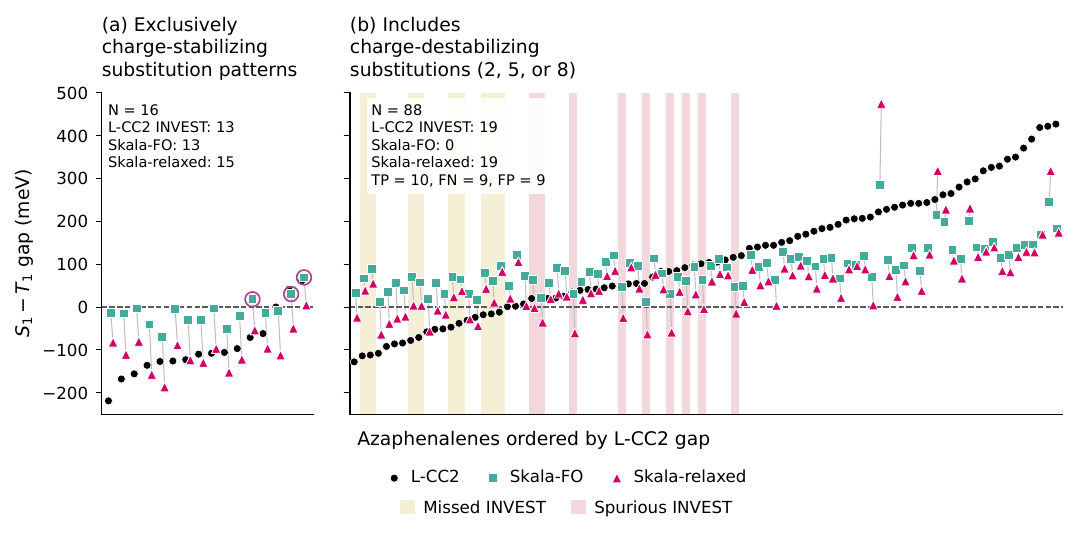}
    \caption{
    Singlet--triplet gaps of 104 azaphenalenes partitioned according to the absence (a) or
    presence (b) of nitrogen substitution at the topologically charge-destabilizing positions
    2, 5, and 8.
    Molecules within each subset are ordered by their L-CC2 singlet--triplet gaps.
    Black circles, light-green squares, and dark-green triangles denote the L-CC2,
    frozen-orbital \sk{}-1.1, and relaxed-orbital
    \sk{}-1.1 gaps, respectively.
    Gray line segments connect the frozen- and
    relaxed-orbital gaps for each molecule. 
    The dashed horizontal line indicates the zero-gap boundary.
    Open magenta circles in panel (a) highlight
    non-inverted frozen-orbital predictions.
    Yellow and red shaded regions in panel (b)
    indicate missed and spurious INVEST predictions,
    respectively, for relaxed-orbital \sk{}-1.1.
    }
    \label{fig:AP_topological_selectivity}
\end{figure}

As shown in Fig.~\ref{fig:AP_topological_selectivity}, FO-\sk{} predicts negative singlet--triplet gaps exclusively for azaphenalenes without nitrogen substitution at the topologically charge-destabilizing positions.
Three members of this subset, 1-azaphenalene, 1,4-diazaphenalene, and 1,4,7-triazaphenalene,
exhibit non-inverted singlet--triplet ordering at the L-CC2 level.
As discussed previously \citep{majumdar2026insights}, the non-inverted ordering in these molecules is associated with HOMO--LUMO mixing upon symmetry lowering.
Remarkably, FO-\sk{} yields only two misclassifications within this topological subset:
a spurious inversion for 1-azaphenalene and a missed inversion for 1,3,4,7-tetraazaphenalene
($C_s$ symmetry).
For azaphenalenes containing nitrogen at one or more of the charge-destabilizing positions,
FO-\sk{} consistently predicts non-negative gaps, whereas inversion can emerge upon
excited-state orbital relaxation.

This systematic distinction indicates that the differential spin-dependent XC energetics
described by \sk{} are sensitive to the topology of nitrogen substitution within the phenalene
framework.
Furthermore, the role of differential orbital relaxation in recovering singlet--triplet
inversion depends on the underlying substitution pattern.
The enhanced recovery of reference INVEST systems upon orbital relaxation is, however,
accompanied by the occurrence of spurious inversions.

\begin{figure}[!htbp]
    \centering
    \includegraphics[width=\linewidth]
    {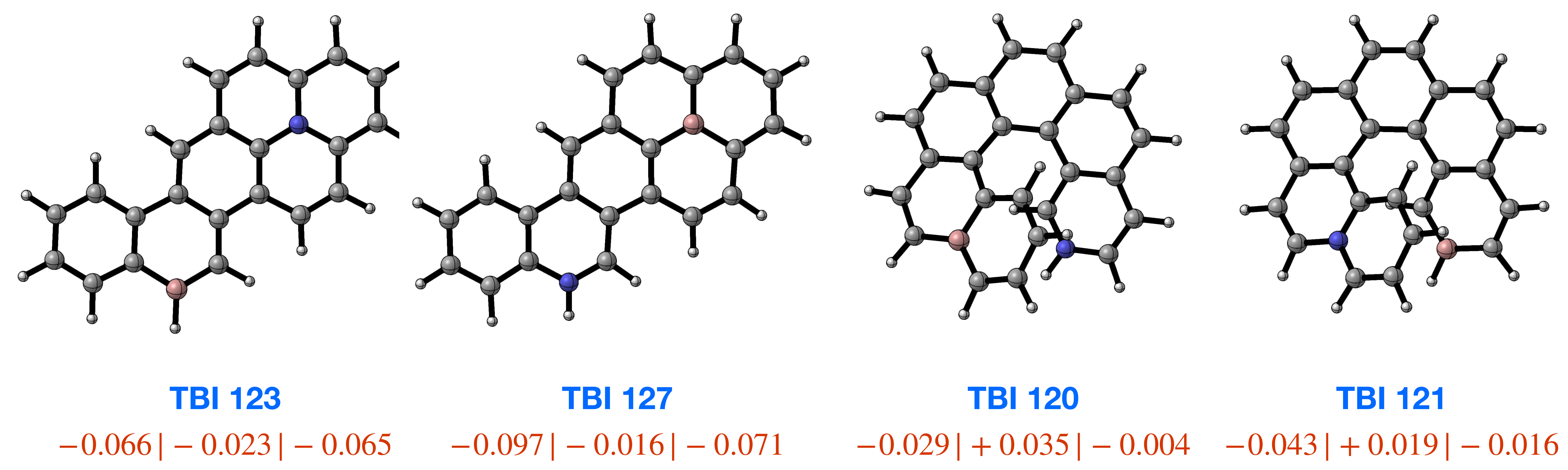}
    \caption{
    Representative boron--nitrogen-containing polycyclic aromatic hydrocarbons (BNPAHs)
    illustrating the structure-dependent role of excited-state orbital relaxation in
    singlet--triplet inversion.
    Each pair of molecules is related by the interchange of boron and nitrogen positions.
    For the azaphenalene-like structures (TBI~123 and TBI~127), \sk{}-1.1 recovers
    inversion within the frozen-orbital approximation. 
    In contrast, for the helical structures (TBI~120 and TBI~121), inversion is recovered
    only upon excited-state orbital relaxation.
    The three values below each structure denote the singlet--triplet gaps (in eV) obtained
    from L-CC2, FO-\sk{}@\sk{}, and relaxed-orbital \sk{}, respectively.
    Boron and nitrogen atoms are shown in pink and blue, respectively.
    }
    \label{fig:bnpah}
\end{figure}

Further evidence of structural selectivity appears in the BNPAHs.
Figure~\ref{fig:bnpah} presents two representative pairs of reference INVEST molecules, with the
members of each pair related by interchange of the boron and nitrogen positions.
The first pair (TBI~123 and TBI~127) contains azaphenalene-like structural motifs, whereas
the second pair (TBI~120 and TBI~121) comprises helical structures.

For the azaphenalene-like pair, FO-\sk{} predicts negative singlet--triplet gaps of $-0.023$ and
$-0.016$~eV, respectively.
In contrast, the two helical structures exhibit positive frozen-orbital gaps of 0.035 and
0.019~eV, despite their inverted ordering at the L-CC2 level.
Inversion in the latter pair is recovered only upon excited-state orbital relaxation.

Interestingly, the qualitative dependence of inversion on orbital relaxation is preserved
upon interchange of the boron and nitrogen positions within each pair.
These observations suggest that the ability of \sk{} to recover inversion without excited-state
orbital relaxation depends not only on the assignment of boron and nitrogen positions,
but also on the underlying molecular framework.

Taken together, the three molecular families reveal distinct patterns in the performance
of FO-\sk{}. 
While all seven reference INVEST NAHs are recovered without excited-state orbital relaxation,
the occurrence of frozen-orbital inversion in azaphenalenes is strongly dependent on the
nitrogen substitution topology.
Similarly, the representative BNPAHs illustrate a contrasting dependence on excited-state
orbital relaxation between azaphenalene-like and helical structural motifs.

These chemically systematic trends indicate that the weak correlation with the reference
INVEST gaps does not preclude the ability of FO-\sk{} to recognize structural and topological features relevant to inversion. 
Predicting the occurrence and reproducing the magnitude of inversion thus constitute distinct aspects of functional performance.

The observed structural and topological selectivity motivates an investigation of whether the electronic-structure features relevant to inversion are specific to
self-consistent \sk{} orbitals or are already encoded in ground-state orbitals generated by conventional XC functionals.

\subsection{Latent electronic-structure information in conventional ground-state orbitals}
\label{sec:skala_diagnostic}

The ability of \sk{}-1.1 to recover singlet--triplet inversion within the frozen-orbital approximation raises the question of whether this behaviour depends critically on its self-consistent ground-state orbitals or whether the electronic information relevant to inversion is already encoded in the ground-state orbitals generated
by conventional XC functionals.
To address this question, we first consider heptazine as a representative INVEST system
and examine the dependence of its frozen-orbital excitation energies and singlet--triplet gaps
on the choice of ground-state functional and the XC functional employed for energy evaluation.

\begin{figure}[!htbp]
    \centering
    \includegraphics[width=\linewidth]
    {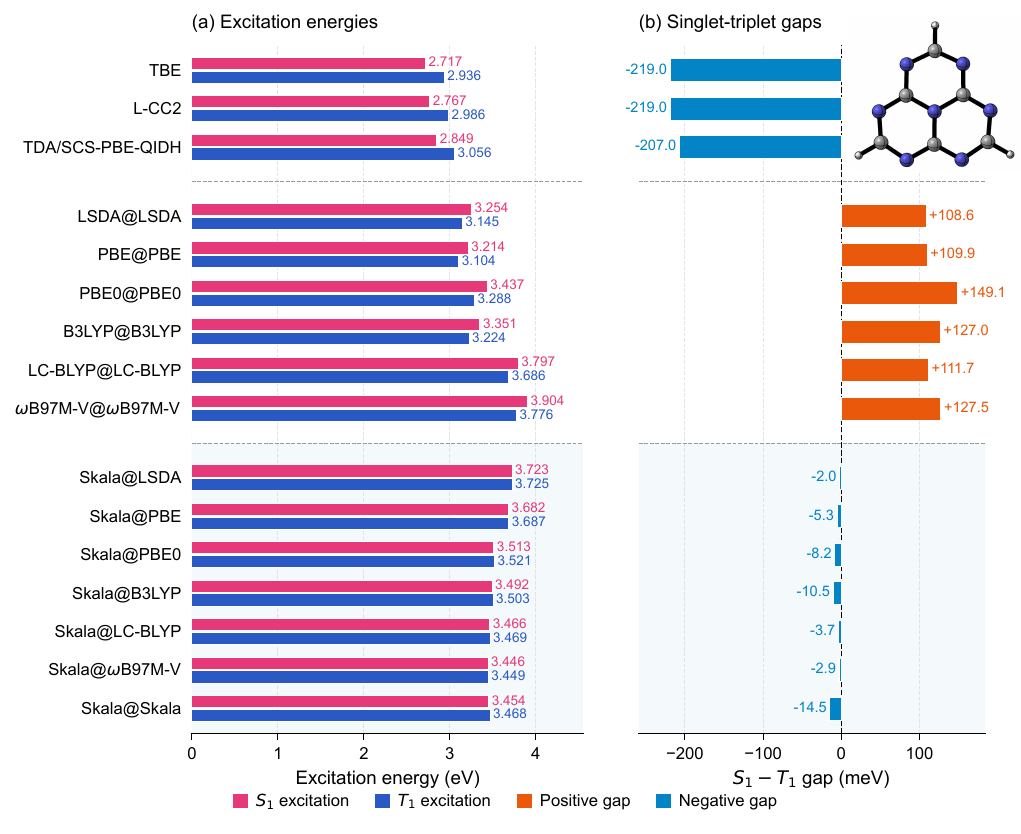}
    \caption{
    Dependence of the frozen-orbital excitation energies and singlet--triplet gaps of heptazine
    on the underlying ground-state orbitals and the XC functional employed for energy evaluation.
    The molecular structure of heptazine is shown in the upper-right corner.
    In the notation FO-\sk{}@PBE, for example, \sk{}-1.1 is used to evaluate the frozen-orbital
    energies using PBE ground-state orbitals.
    The theoretical best estimate (TBE), L-CC2, and TDA/SCS-PBE-QIDH results are included
    for comparison.
    (a) Singlet and triplet excitation energies
    and (b) corresponding singlet--triplet gaps.
    Blue and orange bars in panel (b) denote positive and negative gaps, respectively.
    The shaded region highlights calculations in which \sk{}-1.1 is employed for the
    frozen-orbital energy evaluation.
    }
    \label{fig:heptazine_fo_orbitals}
\end{figure}

As shown in Fig.~\ref{fig:heptazine_fo_orbitals}, all conventional XC functionals evaluated using their respective self-consistent ground-state orbitals yield positive frozen-orbital
singlet--triplet gaps for heptazine, ranging from approximately 109 to 149~meV.
In contrast, \sk{}-1.1 predicts negative gaps for all seven ground-state orbital sets
considered, with the magnitude of inversion ranging from approximately 2.0~meV using
LSDA orbitals to 14.5~meV using self-consistent \sk{}-1.1 orbitals.

Although the magnitude of inversion depends on the underlying ground-state orbitals,
its occurrence is preserved across all orbital sets investigated.
These results demonstrate that self-consistent \sk{}-1.1 orbitals are not a prerequisite
for frozen-orbital inversion in heptazine.
Rather, the electronic information necessary for recovering inversion with \sk{} appears
to be already encoded in the ground-state orbitals generated by conventional XC
functionals, whose own energy expressions do not yield inversion.
The small magnitude of the predicted inversion nevertheless warrants consideration of its
sensitivity to the basis set and numerical integration grid.

To examine whether this observation extends beyond heptazine, we evaluated frozen-orbital
excitation energies with \sk{}-1.1 using PBE ground-state orbitals (FO-\sk{}@PBE) across
the molecular dataset. 
Comparison with FO-PBE@PBE allows us to examine the effect of changing the XC energy
expression while retaining identical ground-state orbitals.
Comparison with FO-\sk{}@\sk{}, on the other hand, allows us to assess the influence
of the underlying ground-state orbitals while retaining the same XC energy expression.

\begin{figure}[htbp]
    \centering
    \includegraphics[width=0.75\linewidth]
    {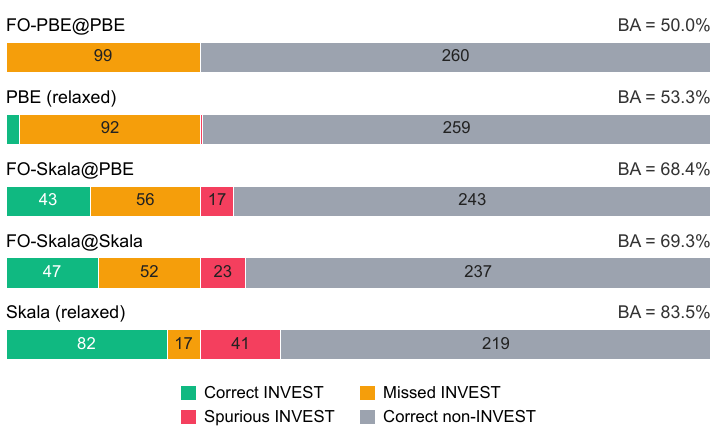}
    \caption{
    INVEST classification using frozen- and relaxed-orbital PBE and \sk{}-1.1 protocols
    for the common subset of 359 molecules, comprising 99 reference INVEST and
    260 reference non-INVEST systems. Numbers within the bars indicate molecular
    counts in the corresponding classification categories, with balanced accuracy (BA)
    indicated above each bar. Four molecules were excluded owing to
    convergence failures in the relaxed-orbital
    calculations with PBE (one molecule) and
    \sk{}-1.1 (three molecules).
    }
    \label{fig:foskala_BA}
\end{figure}

To ensure a consistent comparison, the analysis was restricted to the common subset of 359
molecules for which valid results were available for all five protocols.
According to the L-CC2 reference gaps, this subset comprises 99 INVEST and 260 non-INVEST
molecules.

As shown in Fig.~\ref{fig:foskala_BA}, FO-PBE@PBE predicts non-negative singlet--triplet
gaps for all 359 molecules, yielding a BA of 50.0\%.
Excited-state orbital relaxation within PBE provides only a marginal improvement,
increasing the BA to 53.3\%.

In contrast, replacing the PBE XC energy expression with that of \sk{}-1.1 while
retaining identical frozen orbitals increases the BA to 68.4\%.
The resulting FO-\sk{}@PBE protocol correctly identifies 43 of the 99 reference INVEST
molecules, with only 17 spurious inversion predictions among the 260 reference
non-INVEST molecules.
Remarkably, its classification performance is comparable to that obtained using
self-consistent \sk{}-1.1 ground-state orbitals (BA = 69.3\%).

Changing the XC functional from PBE to \sk{} while retaining identical ground-state orbitals
increases the BA by 18.4 percentage points, whereas replacing the PBE orbitals with
self-consistent \sk{} orbitals increases it by only a further 0.9 percentage points.
Since FO-PBE@PBE and FO-\sk{}@PBE employ identical spatial orbitals, the former improvement
originates entirely from differences in the spin-dependent XC energy evaluation.
The comparatively small change in BA upon replacing the underlying orbitals indicates that the ability of \sk{} to discriminate between INVEST and non-INVEST systems is largely retained when
conventional PBE ground-state orbitals are employed.

For comparison with the other excited-state methods, we additionally considered a common
subset of 336 molecules (93 reference INVEST
and 243 reference non-INVEST systems), for which valid results from relaxed B3LYP,
relaxed PBE0, and TDA/SCS-PBE-QIDH were also available.
On this subset, FO-\sk{}@PBE and FO-\sk{}@\sk{} yield BAs of 68.8\% and
69.7\%, respectively, compared with 80.0\%, 81.4\%, and 82.6\% for relaxed B3LYP,
PBE0, and \sk{}-1.1, respectively. TDA/SCS-PBE-QIDH exhibits the highest
BA of 92.1\%.

Although FO-\sk{}@PBE does not attain the classification performance of the relaxed
hybrid functionals or TDA/SCS-PBE-QIDH, the significance of these results lies in
the recovery of singlet--triplet inversion using ground-state orbitals for which the
parent functional invariably predicts non-inverted ordering within the frozen-orbital
approximation. 
Thus, the inability of a conventional XC functional to recover inversion does not
necessarily imply that its ground-state electronic structure lacks the information
relevant to inversion.

Together with the orbital-dependence analysis of heptazine, these results suggest that
machine-learned XC functionals can uncover and exploit latent electronic-structure
information encoded in the ground-state densities and orbitals generated by
conventional XC functionals.
The limitations of conventional density functional approximations (DFAs) may therefore arise not only from deficiencies
in the ground-state electronic structure they generate, but also from their inability
to translate the electronic information encoded therein into the appropriate
spin-dependent energetics.

\section{Conclusions}

The present investigation establishes singlet--triplet inversion as a sensitive probe of the spin-dependent energetics encoded in a machine-learned XC functional.
Among the functionals investigated, \sk{}-1.1 uniquely recovers inversion on frozen ground-state orbitals, suggesting that its learned XC representation effectively
incorporates differential correlation-like contributions sufficient to overcome the exchange-driven triplet preference without excited-state orbital relaxation.
Although the frozen-orbital excitation energies show substantial errors, the strong correlation between the singlet and triplet excitation-energy errors leads to considerable error cancellation in the singlet--triplet gaps. 
Orbital relaxation substantially improves the individual excitation energies and increases
the balanced INVEST classification accuracy from 69.4\% to 83.6\%.
Although relaxed \sk{} yields competitive singlet--triplet gap errors within the INVEST
subset, conventional global hybrid functionals and TDA/SCS-PBE-QIDH yield lower gap MAEs
across the complete dataset. 
Nevertheless, quantitatively reproducing the molecular variation of small inverted gaps
remains challenging.
Importantly, frozen-orbital inversion exhibits chemically meaningful structural and topological selectivity. 
The contrasting behaviour observed among non-alternant hydrocarbons, azaphenalenes, and
representative BN-substituted polycyclic aromatic hydrocarbons indicates that the relative importance of learned XC energetics and differential excited-state orbital relaxation depends on the underlying molecular structure. 
Thus, the weak correlation with the reference INVEST gaps does not imply an absence of
chemically meaningful information in the predictions of FO-\sk{}.

A particularly significant finding is that much of the ability of FO-\sk{} to recover inversion is retained when its self-consistent ground-state orbitals are replaced by PBE orbitals. 
Since PBE consistently predicts non-negative singlet--triplet gaps using these same frozen orbitals, the difference in the predicted spin ordering originates entirely from the XC energy evaluation. 
This observation suggests that electronic information relevant to singlet--triplet inversion is already encoded in the ground-state electronic structure generated by PBE, but remains unexploited by its semilocal XC energy expression.
While the present investigation is restricted to HOMO$\rightarrow$LUMO-targeted configurations
and employs an approximate spin-purification procedure, these findings may have implications
beyond singlet--triplet inversion.
The limitations of conventional DFAs may arise not only from deficiencies in the ground-state electronic structure they generate, but also from their inability to translate the electronic information encoded therein
into the appropriate energetics. 
Machine-learned XC functionals may thus serve not merely to improve the self-consistent
electronic structure, but also to uncover and exploit latent electronic-structure information
encoded in the ground-state densities and orbitals generated by conventional functionals.

\section{Supplementary Information}

The \tbi{} dataset~\cite{TBI} provides the optimized
ground-state molecular geometries and reference L-CC2
vertical excitation energies of all 363 molecules
investigated in this work. The accompanying website
provides access to the dataset and an interactive
platform for on-the-fly analysis and visualization
of the molecule-resolved results. All numerical data
and Python scripts for reproducing the calculations
reported in this work are also available through
the website.

\section{Data Availability}
The data supporting the findings of this study are provided in the article and its supplementary material.

\section{Acknowledgments}
We acknowledge the support of the 
Department of Atomic Energy, Government
of India, under Project Identification No.~RTI~4007. 
All calculations have been performed using the Helios computer cluster, 
which is an integral part of the MolDis 
Big Data facility, 
TIFR Hyderabad \href{http://moldis.tifrh.res.in}{(http://moldis.tifrh.res.in)}.

\section{Author Declarations}

\subsection{Author contributions}
\noindent 
{\bf AM}: 
Conceptualization (equal); 
Analysis (equal); 
Data collection (equal); 
Review \& editing (equal);
Writing (equal).
{\bf RR}: Conceptualization (equal); 
Analysis (equal); 
Data collection (equal); 
Funding acquisition; 
Project administration and supervision; 
Resources; 
Review \& editing (equal);
Writing (equal).

\subsection{Conflicts of Interest}
The authors have no conflicts of interest to disclose.

\bibliographystyle{unsrtnat}
\bibliography{references}

\end{document}